\documentclass[lettersize,journal]{IEEEtran}
\usepackage[utf8]{inputenc}

\usepackage{amssymb}
\usepackage{amsmath}

\usepackage{graphicx}

\usepackage{stfloats}

\usepackage{multirow}

\usepackage{siunitx}

\usepackage{microtype}

\usepackage{xurl}

\usepackage[hidelinks]{hyperref}

\usepackage{placeins}

\usepackage{capt-of}

\usepackage{tabularx}

\usepackage{array}

\usepackage{cite}

\usepackage[caption=false,font=normalsize,labelfont=sf,textfont=sf]{subfig}
\usepackage{algorithmic}
\usepackage{algorithm}
\usepackage{textcomp}
\usepackage{stfloats}
\usepackage{url}
\usepackage{verbatim}

\begin{document}

\title{UKF-Enhanced TinyML-based Online SOH Estimation for Li-ion Battery Management}

\author{Hyungjun Ha, Aryan Chollera, and Byunghoo Jung,~\IEEEmembership{Member,~IEEE}%
\thanks{Hyungjun Ha, Aryan Chollera, and Byunghoo Jung are with the Department of Electrical and Computer Engineering, Purdue University, West Lafayette, IN 47907 USA.}%
\thanks{Corresponding author: Hyungjun Ha (e-mail: ha101@purdue.edu).}%
}

\maketitle

\pagestyle{empty}

\begin{abstract}
Accurate and deployable Li-ion battery state-of-health (SOH) estimation is critical for safe and reliable operation in electric vehicles and other applications. Conventional model-based methods provide physical interpretability but remain sensitive to modeling assumptions and tuning, whereas many data-driven methods rely on high-dimensional inputs, temporal windows, or additional sensing hardware that limit real-time embedded deployment. This paper proposes a physics-informed hybrid framework for online, minimum-latency SOH estimation that combines unscented Kalman filter (UKF)-based joint state and parameter estimation with lightweight neural networks. The filter extracts structured degradation indicators, namely,
estimated capacity and internal resistance from online voltage, current, and temperature measurements. Next, randomized usage profiles from the NASA battery aging dataset are used to compare different feature configurations and neural backbones, and the configuration with the highest accuracy is selected for further experiments. A focused analysis of robustness to multiple full-precision (FP32) training variants is performed, with the best performing variant achieving an RMSE of 0.3484\%. Furthermore, the effect of post-training quantization on the variants is evaluated, and the results indicate that the accuracy after dynamic-range quantization is preserved. The best quantized variant achieves an RMSE of 0.3540\%; therefore, this variant is deployed on the STM32G474RE microcontroller, where the model size reduction is 87.58\% w.r.t. FP32, and the inference latency is 1.883~ms. These results demonstrate accurate and stable online SOH estimation that can be directly implemented within battery management systems of electric vehicles, electric vertical take-off and landing aircraft, and battery energy storage systems.
\end{abstract}

\begin{IEEEkeywords}
Battery management systems (BMS), Lithium-ion (Li-ion) batteries, physics-informed machine learning, state-of-health (SOH) estimation, unscented Kalman filter (UKF), TinyML
\end{IEEEkeywords}

%
\IEEEpeerreviewmaketitle

\section{Introduction}

\IEEEPARstart{L}{ithium-ion} (Li-ion)
batteries are widely used in electric vehicles (EVs),
unmanned aerial systems, and battery energy storage systems (BESSs)
\cite{barre_review_2013,vetter_ageing_2005,birkl_degradation_2017}.
As these systems move toward large-scale and safety-critical
deployment, reliable state-of-health (SOH) estimation becomes
essential for predictive maintenance, safety management, and lifetime
optimization
\cite{barre_review_2013,birkl_degradation_2017}. In this work, SOH refers to
capacity-based SOH, i.e., the available discharge capacity relative
to the nominal capacity, unless otherwise stated.

Battery aging, which is tightly linked to SOH degradation, arises from coupled electrochemical and mechanical
mechanisms and often exhibits nonlinear degradation behavior over the
lifetime
\cite{kabir_degradation_2017,yang_modeling_2017,
sarasketa-zabala_understanding_2015}. Most of the existing SOH estimation methods can be broadly categorized into
model-based and data-driven approaches
\cite{barre_review_2013,xu_data-driven_2022,fan_novel_2020}.
Model-based methods, including OCV-based estimation, extended Kalman filter (EKF), and unscented Kalman filter (UKF),
offer physical interpretability by embedding electrochemical or
equivalent-circuit relationships into the estimator. However, their
performance depends strongly on model assumptions, OCV--SOC
characterization, and covariance tuning, and may degrade under
temperature variation and realistic driving conditions
\cite{plett_extended_2004,plett_sigma-point_2006,theliander_battery_2020,
hosseininasab_state--health_2022,xing_state_2014}.

In contrast, Data-driven methods learn degradation patterns directly from measured
signals and have demonstrated strong predictive accuracy
\cite{fan_novel_2020,xu_data-driven_2022}. However, embedded deployment imposes additional constraints
on model size, latency, and quantization robustness, so these methods are not
necessarily suitable for online applications and TinyML-based SOH estimation
\cite{jacob_quantization_2018,giazitzis_tiny_2024,yadav_edge_2024,weng_cnn-based_2025}. Furthermore, many existing
approaches rely on electrochemical impedance spectroscopy (EIS),
partial charging segments, or temporal windows that introduce sensing
overhead or intrinsic inference latency
\cite{liu_state--health_2023,obregon_convolutional_2023,
zhang_state--health_2025,kohtz_physics-informed_2022,wang_state_2019}.

These observations motivate a hybrid framework that preserves the
physical structure of model-based estimation while avoiding direct
dependence on EIS measurements or window-based aggregation. Therefore, in this
work, UKF is used as a structured physics layer that extracts latent
degradation indicators, such as available capacity and internal
resistance from online voltage, current, and temperature measurements.
These UKF-derived variables are then organized into multiple feature
configurations for TinyML-based SOH estimation. These configurations include both standalone UKF-based features and features that include both UKF-derived health indicators and measured signals.

The contributions of this study are summarized as follows:
\begin{itemize}
    \item A joint state and parameter estimation UKF framework that extracts
    interpretable degradation-related indicators directly from the online battery
    measurements.

    \item A physics-informed feature construction strategy for instantaneous SOH prediction.

    \item A staged evaluation protocol that screens feature configurations and lightweight neural backbones, conducts analysis on the robustness of the best-performing combination under full-precision training variants, and performs quantization as well as embedded deployment of the best-performing training variant.
\end{itemize}

Overall, the proposed framework bridges physics-based state
estimation and deployment-efficient machine learning, providing a
practical pathway towards real-time online SOH monitoring in
resource-constrained battery management systems (BMSs).

\section{Related Work}

\subsection{Model-Based SOH Estimation}

Model-based SOH estimation approaches track degradation-related
quantities such as capacity fade and internal resistance growth using
OCV--SOC relationships, electrochemical models, or equivalent-circuit
models (ECMs) \cite{barre_review_2013, plett_extended_2004, zheng_co-estimation_2016}.
Among them, Kalman-filters, including EKF and UKF, are
widely used by augmenting the state vector with slowly varying
capacity and resistance parameters to enable joint state and parameter
estimation
\cite{plett_extended_2004,plett_sigma-point_2006,hu_online_2011,
zheng_co-estimation_2016}. These methods provide strong physical
interpretability, but their performance remains sensitive to model
assumptions, OCV--SOC characterization, covariance tuning, and
operating conditions such as temperature variation and realistic
drive cycles \cite{plett_sigma-point_2006,theliander_battery_2020, xing_state_2014,timilsina_battery_2023}.

\subsection{Data-Driven SOH Estimation}

Data-driven approaches estimate SOH directly from measured signals. They
have demonstrated competitive prediction accuracy across a wide range
of learning-based formulations for battery health prediction
\cite{xu_data-driven_2022,fan_novel_2020,bao_multi-state_2023,
li_state_2023, li_forecasting_2022}. However, a substantial
portion of this literature relies on EIS or window-/segment-based capacity-related
features. Though EIS-based methods can provide rich degradation-sensitive information
for battery SOH estimation
\cite{liu_state--health_2023,jiang_comparative_2022,
zhang_identifying_2020,obregon_convolutional_2023, hu_application_2023}, practical
use often requires careful measurement protocols, preprocessing, and in
many cases, additional hardware or excitation signals that are not
readily available in practical battery management systems
\cite{santoni_guide_2024,lazanas_electrochemical_2023,
hallemans_operando_2022}. Window- or
segment-based features introduce a different limitation, that is, SOH
can only be inferred after the corresponding temporal segment has been
observed, which leads to intrinsic inference latency
\cite{wang_state_2019,kohtz_physics-informed_2022,
yang_machine-learning_2021}. Thus, strong prediction accuracy in
prior data-driven work does not necessarily imply compatibility with embedded SOH estimation.

Recent work has focused on deployment-oriented battery
intelligence using TinyML techniques, where compact neural networks
and quantized inference pipelines are implemented on microcontrollers
\cite{crocioni_li-ion_2020,mazzi_state_2022,giazitzis_tiny_2024,
yadav_edge_2024,weng_prediction_2024,weng_cnn-based_2025}. In particular, Giazitzis
\textit{et al.} showed that SOH estimation from EIS measurements can
be performed using compact models suitable for edge deployment
\cite{giazitzis_tinyml_2025}, and more recent work has extended this
direction to module-level implementations \cite{giazitzis_embedded_2026}. These studies highlight the importance of model size, latency, and
quantization robustness in deployment-oriented pipelines
\cite{jacob_quantization_2018,flores_kolmogorovarnold_2025,
giazitzis_tiny_2024,weng_prediction_2024}. However, they still rely
on impedance measurements or partial-charge information rather than
direct instantaneous inference from online-measurable signals
\cite{giazitzis_tinyml_2025,giazitzis_embedded_2026}.

\subsection{Hybrid Methods for SOH Estimation}

Hybrid approaches that integrate model-based estimation with data-driven learning have received increasing attention, as physically meaningful intermediate variables can enhance both interpretability and robustness in downstream learning models
\cite{wang_hybrid_2024,wang_physics-informed_2024,salem_physics-informed_2025}. For example, \cite{wang_hybrid_2024} combines EKF with a neural network for SoC estimation, while \cite{wang_physics-informed_2024} employs a hybrid of state-space models and a neural network for battery degradation analysis. In contrast, \cite{salem_physics-informed_2025} investigates physics-informed reinforcement learning for SoH estimation. However, none of these studies address the feasibility of embedded deployment, nor do they examine the combined use of EKF/UKF and neural networks for accurate SoH estimation. 

Since UKF yields physically meaningful health indicators, incorporating them into neural networks may significantly improve estimation accuracy, which is the focus of this study. Furthermore, the proposed method relies solely on voltage, current, and temperature measurements, which are already available in battery management systems, and also investigates TinyML-based deployment on microcontrollers. Consequently, it can be integrated directly into battery management systems of EVs, electric Vertical Take-Off and Landing (eVTOL) aircraft, and BESSs.

In conclusion, most prior studies have either emphasized estimation
accuracy or deployment efficiency. Furthermore, no work jointly addresses the need for
EIS-free sensing, minimum-latency SOH inference, and a
deployment-oriented framework. To the best of our knowledge, this study is among the first efforts to integrate these objectives within a single methodology.

\section{Methodology}

\begin{figure*}[!t]
    \centering
    \includegraphics[width=\textwidth]{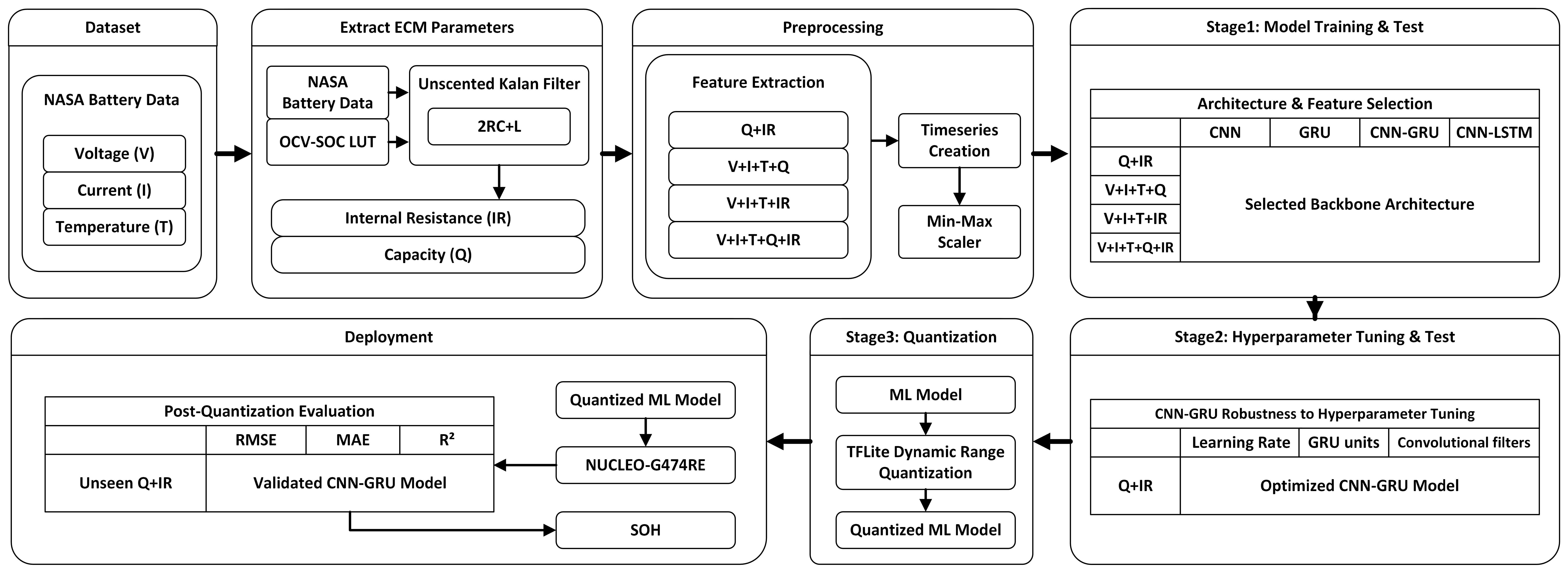}
    \caption{Overall framework of the proposed SOH estimation architecture.}
    \label{fig:framework}
\end{figure*}

The proposed framework adopts a hybrid architecture in which a
model-based state estimator first extracts degradation-sensitive
latent variables and a subsequent data-driven model predicts SOH from
these physically interpretable features.
Figure~\ref{fig:framework} summarizes the overall workflow. Online
battery measurements, namely voltage, current, and temperature, are
processed by the UKF-based state and parameter estimator to obtain
physics-informed latent variables, such as estimated capacity and
internal resistance. These variables are then used as a compact feature vector for lightweight
neural-network-based SOH estimation, followed by quantization and deployment on the STM32G474RE microcontroller. A point to note is that UKF is
used as an intermediate model-based layer rather than as a standalone
SOH estimator.

\subsection{Data Sources and Measurement Signals}

This study uses the NASA Li-ion battery aging dataset, which
provides long-term cycling data under randomized current profiles
designed to emulate realistic operating conditions
\cite{noauthor_randomized_nodate, dos_reis_lithium-ion_2021}.
The dataset contains time-series measurements of terminal voltage
$V$, current $I$, and temperature $T$, which are signals commonly
available in practical battery management systems
\cite{barre_review_2013}. To ensure compatibility with fully online,
low-cost implementation, only $V$, $I$, and $T$ are used in this work.

Because the NASA dataset does not directly provide OCV--SOC
characterization, OCV--SOC data for Li-ion cells with comparable
chemistry and form factor are obtained from the University of
Maryland CALCE battery dataset
\cite{noauthor_battery_nodate}. This data
is used to fit the parametric OCV--SOC relationship required for the
model-based joint state and parameter-estimation framework.

\subsection{OCV--SOC Curve Fitting}
\label{sec:ocv_soc_fitting}

CALCE data for INR 18650-20R
Li-ion cells is used to fit a nonlinear OCV--SOC
relationship. A commonly used
parametric form is adopted
\cite{weng_unified_2014,lee_state--charge_2008}:
\begin{equation}
V_{\mathrm{OCV}}(z)
=
\alpha_0
+ \alpha_1 z
+ \alpha_2 \ln(z)
+ \alpha_3 \ln(1 - z)
+ \alpha_4 \exp(-\alpha_5 z),
\label{eq:ocv_soc}
\end{equation}
where $z \in (0,1)$ denotes the SOC and $\boldsymbol{\alpha_i}$ denotes the
fitting coefficient for $i=0, 1...5$.

\begin{figure}[t]
    \centering
    \includegraphics[width=\linewidth]{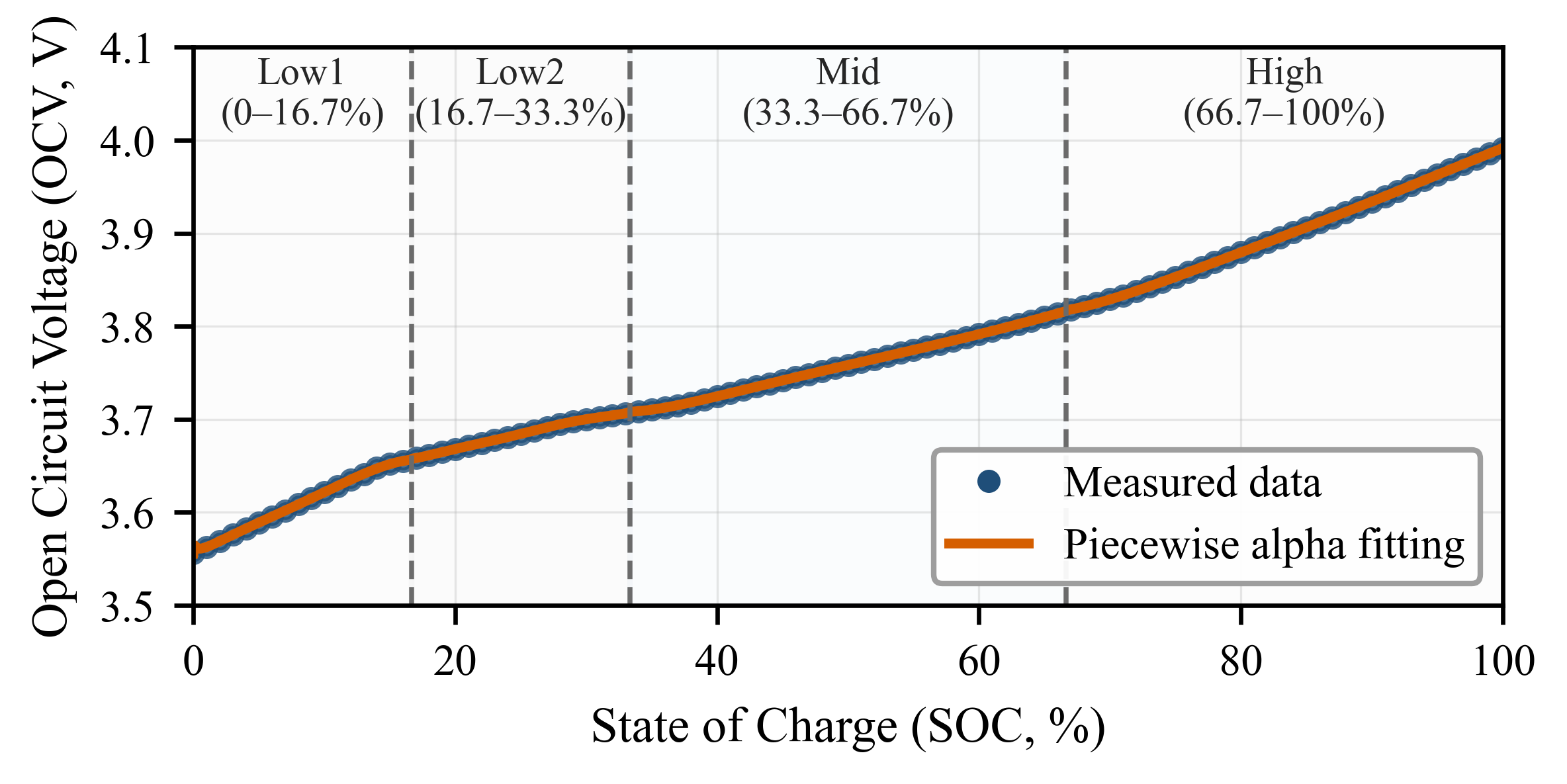}
    \caption{OCV--SOC curve fitting results using a piecewise
    parametric model.}
    \label{fig:ocv_soc}
\end{figure}

To improve accuracy over the full SOC range, a piecewise fitting
strategy is applied over low-, mid-, and high-SOC regions, with an
additional subdivision in the low-SOC region to better capture its
strong nonlinearity. Fig.~\ref{fig:ocv_soc} shows the resulting fit,
which closely matches the measured OCV data across the full SOC
range.

The fitted model achieves an overall RMSE of 0.2~mV and a maximum
error below 0.6~mV, indicating excellent agreement with the measured
OCV data. The resulting OCV-SOC function is then
embedded in the state-estimation model.

\subsection{Battery Modeling}

\begin{figure}[t]
    \centering
    \includegraphics[width=\linewidth]{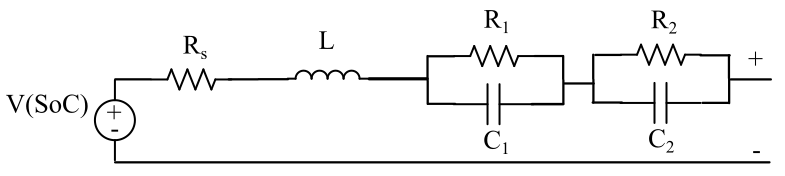}
    \caption{Second-order equivalent circuit model (2RC+L).}
    \label{fig:2rc_l_model}
\end{figure}

A second-order equivalent circuit model
(2RC+L) is adopted to describe the terminal-voltage behavior of the
Li-ion cell, as shown in Fig.~\ref{fig:2rc_l_model}
\cite{plett_extended_2004,hu_comparative_2012,
he_evaluation_2011,chollera_spice-compatible_2026}. 
In this model, $R_s$ denotes the
ohmic resistance, the two RC branches represent short- and long-term
polarization dynamics, and the inductive term $L$ captures
high-frequency current transients. The equilibrium voltage is given
by the fitted OCV--SOC function in
Section~\ref{sec:ocv_soc_fitting}.

The continuous-time state vector is defined as
\begin{equation}
\mathbf{x}(t)=
\begin{bmatrix}
z(t) & v_{p1}(t) & v_{p2}(t)
\end{bmatrix}^{\top},
\end{equation}
where $z$ is the SOC and $v_{p1}$ and $v_{p2}$ are the polarization
voltages of the two RC branches. With the sign convention $I(t)>0$
for discharge, the continuous-time dynamics are
\begin{align}
\dot{z}(t) &= -\frac{I(t)}{Q_{\mathrm{cap}}}, \\
\dot{v}_{p1}(t) &=
-\frac{1}{R_1C_1}v_{p1}(t) + \frac{1}{C_1}I(t), \\
\dot{v}_{p2}(t) &=
-\frac{1}{R_2C_2}v_{p2}(t) + \frac{1}{C_2}I(t),
\end{align}
where $Q_{\mathrm{cap}}$ denotes battery capacity.

Assuming piecewise-constant current over each sampling interval
$\Delta t$, the discrete-time SOC update becomes
\begin{equation}
z_{k+1}=z_k-\frac{\Delta t}{
Q{\mathrm{cap},k}}I_k,
\label{eq:soc_update}
\end{equation}
and the discretized polarization-voltage dynamics are
\begin{align}
v_{p1,k+1} &=
e^{-\frac{\Delta t}{R_1C_1}} v_{p1,k}
+
R_1 \left(1-e^{-\frac{\Delta t}{R_1C_1}}\right) I_k,
\label{eq:vp1_update}\\
v_{p2,k+1} &=
e^{-\frac{\Delta t}{R_2C_2}} v_{p2,k}
+
R_2 \left(1-e^{-\frac{\Delta t}{R_2C_2}}\right) I_k.
\label{eq:vp2_update}
\end{align}

The resulting discrete-time state equation is
\begin{equation}
\mathbf{x}_{k+1}
=
\mathbf{A}_k \mathbf{x}_k + \mathbf{B}_k I_k,
\label{eq:discrete_state_space}
\end{equation}
where
\begin{equation}
\mathbf{x}_k=
\begin{bmatrix}
z_k \\
v_{p1,k} \\
v_{p2,k}
\end{bmatrix},
\qquad
\mathbf{A}_k=
\begin{bmatrix}
1 & 0 & 0 \\
0 & e^{-\frac{\Delta t}{R_1C_1}} & 0 \\
0 & 0 & e^{-\frac{\Delta t}{R_2C_2}}
\end{bmatrix},
\end{equation}
and
\begin{equation}
\mathbf{B}_k=
\begin{bmatrix}
-\frac{\Delta t}{Q_{\mathrm{cap},k}} \\
R_1 \left(1-e^{-\frac{\Delta t}{R_1C_1}}\right) \\
R_2 \left(1-e^{-\frac{\Delta t}{R_2C_2}}\right)
\end{bmatrix}.
\end{equation}

The terminal voltage is expressed as
\begin{equation}
V_t(t)=
V_{\mathrm{OCV}}(z(t))
-
v_{p1}(t)
-
v_{p2}(t)
-
R_s I(t)
-
L\frac{dI(t)}{dt},
\end{equation}
and the current derivative is approximated for digital
implementation by \cite{korth_pereira_ferraz_high_2018}
\begin{equation}
\left.\frac{dI}{dt}\right|_{k}
\approx
\frac{I_k-I_{k-1}}{\Delta t}.
\end{equation}
Accordingly, the discrete-time measurement equation becomes
\begin{equation}
\begin{aligned}
V_{k}
&=
h(\mathbf{x}_k,I_k,I_{k-1}) \\
&=
V_{\mathrm{OCV}}(z_k)
-
v_{p1,k}
-
v_{p2,k}
-
R_s I_k
-
L\frac{I_k-I_{k-1}}{\Delta t}.
\end{aligned}
\label{eq:discrete_measurement}
\end{equation}

This nonlinear discrete-time state-space model is used within the UKF
framework described in the next subsection.

\subsection{UKF-Based Joint State and Parameter Estimation}

UKF is employed to jointly estimate internal battery states and
degradation-related parameters using a nonlinear state-space
framework
\cite{plett_sigma-point_2006,hu_online_2011,zheng_co-estimation_2016}.
Unlike EKF, UKF propagates deterministically selected sigma points
through the nonlinear process and measurement functions without
explicit local linearization, which makes it suitable for the
nonlinear 2RC+L model (due to the OCV--SOC relationship)
\cite{julier_new_nodate,wan_unscented_2000,julier_unscented_2004}.

The augmented state vector is defined as
\begin{equation}
\mathbf{x}_{a,k}=
\left[
z_k\;
v_{p1,k}\;
v_{p2,k}\;
Q_{\mathrm{cap},k}\;
R_{s,k}\;
R_{1,k}\;
C_{1,k}\;
R_{2,k}\;
C_{2,k}\;
L_k
\right]^{\top},
\end{equation}
which includes the dynamic states
$(z_k,v_{p1,k},v_{p2,k})$ and the slowly varying degradation-related
parameters, namely, capacity, and ECM parameters
$(Q_{\mathrm{cap},k},R_{s,k},R_{1,k},C_{1,k},R_{2,k},C_{2,k},L_k)$.

The nonlinear process model is written as
\begin{equation}
\mathbf{x}_{a,k+1}=f(\mathbf{x}_{a,k},I_k)+\mathbf{w}_k,
\end{equation}
where $f(\cdot)$ for the dynamic states is constructed from the discrete-time battery model
in \eqref{eq:discrete_state_space}. The process noise is assumed
Gaussian:
\begin{equation}
\mathbf{w}_k \sim \mathcal{N}(\mathbf{0},\mathbf{Q}_{\mathrm{proc}}),
\end{equation}
where $\mathbf{Q}_{\mathrm{proc}}$ denotes the process-noise
covariance.

Let the parameter subvector be
\begin{equation}
\boldsymbol{\theta}_k=
\begin{bmatrix}
Q_{\mathrm{cap},k} &
R_{s,k} &
R_{1,k} &
C_{1,k} &
R_{2,k} &
C_{2,k} &
L_k
\end{bmatrix}^{\top}.
\end{equation}
Since degradation is a long-term process,
these quantities are modeled using the random-walk evolution model
\cite{plett_sigma-point_2006}:
\begin{equation}
\boldsymbol{\theta}_{k+1}
=
\boldsymbol{\theta}_k+\mathbf{w}_{\theta,k},
\end{equation}
where $\mathbf{w}_{\theta,k}$ denotes the process noise corresponding to the parameters.

The measurement model follows the discrete-time terminal-voltage
equation in \eqref{eq:discrete_measurement}:
\begin{equation}
V_{k}=h(\mathbf{x}_{a,k},I_k,I_{k-1})+v_k,
\end{equation}
with scalar Gaussian measurement noise
\begin{equation}
\mathbf{w}_k \sim \mathcal{N}(\mathbf{0},\mathbf{R}),
\end{equation}
where $\mathbf{R}$ denotes the measurement-noise variance. Note that the state vector used is $x_{a,k}$, that is, the capacity and ECM parameters are among the states to be estimated.

For an $n$-dimensional augmented state, UKF represents the prior
distribution using $2n+1$ sigma points generated from the prior mean
$\hat{\mathbf{x}}_{a,k-1}$ and covariance $\mathbf{P}_{k-1}$:
\begin{align}
\boldsymbol{\chi}_{k-1}^{(0)} &= \hat{\mathbf{x}}_{a,k-1}, \\
\boldsymbol{\chi}_{k-1}^{(i)} &= \hat{\mathbf{x}}_{a,k-1}
+ \left[\sqrt{(n+\lambda)\mathbf{P}_{k-1}}\right]_i,
\quad i=1,\dots,n, \\
\boldsymbol{\chi}_{k-1}^{(i+n)} &= \hat{\mathbf{x}}_{a,k-1}
- \left[\sqrt{(n+\lambda)\mathbf{P}_{k-1}}\right]_i,
\quad i=1,\dots,n,
\end{align}
where $\lambda$ is the unscented-transform scaling parameter.

The sigma points are propagated through the nonlinear process model:
\begin{equation}
\boldsymbol{\chi}_{k|k-1}^{(i)}
=
f(\boldsymbol{\chi}_{k-1}^{(i)},I_k).
\end{equation}
The predicted state mean and covariance are then given by
\begin{align}
\hat{\mathbf{x}}_{a,k}^{-}
&=
\sum_{i=0}^{2n} W_i^{(m)} \boldsymbol{\chi}_{k|k-1}^{(i)}, \\
\mathbf{P}_{k}^{-}
&=
\sum_{i=0}^{2n} W_i^{(c)}
\left(\boldsymbol{\chi}_{k|k-1}^{(i)}-\hat{\mathbf{x}}_{a,k}^{-}\right)
\left(\boldsymbol{\chi}_{k|k-1}^{(i)}-\hat{\mathbf{x}}_{a,k}^{-}\right)^{\top}
+\mathbf{Q}_{\mathrm{proc}},
\end{align}
where $W_i^{(m)}$ and $W_i^{(c)}$ denote the unscented-transform
weights.

The predicted measurement sigma points are obtained as
\begin{equation}
\mathbf{V}_{k}^{(i)}
=
h(\boldsymbol{\chi}_{k|k-1}^{(i)},I_k,I_{k-1}),
\end{equation}
from which the predicted measurement mean, measurement covariance,
and state-measurement cross-covariance are computed as
\begin{align}
\hat{\mathbf{V}}_k
&=
\sum_{i=0}^{2n} W_i^{(m)} \mathbf{V}_{k}^{(i)}, \\
\mathbf{P}_{VV,k}
&=
\sum_{i=0}^{2n} W_i^{(c)}
\left(\mathbf{V}_{k}^{(i)}-\hat{\mathbf{V}}_k\right)
\left(\mathbf{V}_{k}^{(i)}-\hat{\mathbf{V}}_k\right)^{\top}, \\
\mathbf{P}_{xV,k}
&=
\sum_{i=0}^{2n} W_i^{(c)}
\left(\boldsymbol{\chi}_{k|k-1}^{(i)}-\hat{\mathbf{x}}_{a,k}^{-}\right)
\left(\mathbf{V}_{k}^{(i)}-\hat{\mathbf{V}}_k\right)^{\top}.
\end{align}

The innovation covariance and Kalman gain are
\begin{equation}
\mathbf{S}_k=\mathbf{P}_{VV,k}+\mathbf{R},
\end{equation}
\begin{equation}
\mathbf{K}_k=\mathbf{P}_{xV,k}\mathbf{S}_k^{-1},
\end{equation}
and the posterior state mean and covariance are updated as
\begin{align}
\hat{\mathbf{x}}_{a,k}
&=
\hat{\mathbf{x}}_{a,k}^{-}
+
\mathbf{K}_k\left(\mathbf{V}_k-\hat{\mathbf{V}}_k\right), \\
\mathbf{P}_k
&=
\mathbf{P}_{k}^{-}
-
\mathbf{K}_k \mathbf{S}_k \mathbf{K}_k^{\top}.
\end{align}

The updated UKF estimates are subsequently used in the
physics-informed feature construction stage described in the next
subsection.

\subsection{Physics-Informed Feature Construction}
\label{sec:physics_informed_features}

In the proposed framework, UKF serves as a physics-informed
transformation layer that converts online measurements into latent
variables with explicit physical meaning. In particular, the
UKF-derived estimated capacity $\widehat{Q}_{\mathrm{cap}}$ and ohmic
resistance $\widehat{R}_s$ are selected as the primary health-related
features because capacity fade and resistance growth are widely
recognized indicators of Li-ion battery aging
\cite{vetter_ageing_2005,barre_review_2013,birkl_degradation_2017}.
Furthermore, among the estimated parameters, the internal resistance is directly
reflected in the terminal-voltage response, whereas the remaining ECM
parameters are more strongly coupled and less practically
identifiable from $V$, $I$, and $T$ alone
\cite{grandjean_structural_2017}.

Although these UKF-derived quantities are interpretable, they remain
dependent on the assumed battery model and noise-covariance selection
\cite{plett_sigma-point_2006,grandjean_structural_2017}. Therefore,
they are not treated as direct SOH labels; instead, they are used as
physics-informed features that can be evaluated either alone or in
combination with raw measurements. The proposed method reduces
residual model-dependent bias while ensuring that the downstream learning
model can exploit degradation-related latent structure.

Accordingly, this study evaluates UKF-only features $[\widehat{Q}_{\mathrm{cap}}, \widehat{R}_s]$
and fused feature configurations that combine $[\widehat{Q}_{\mathrm{cap}}, \widehat{R}_s]$ with measured voltage,
current, and temperature. The detailed configurations are summarized
in Section~\ref{sec:feature_config}. These experiments help determine whether the final SOH predictor benefits more
from compact physics-informed indicators alone or from their fusion
with raw online measurements.

\section{Experiment Setup}

\subsection{Dataset Partitioning}

Experiments are conducted using four Li-ion cells from the NASA
randomized battery usage dataset, namely RW9, RW10, RW11, and RW12
\cite{noauthor_randomized_nodate}. Each cell is cycled under a
distinct randomized current profile designed to emulate EV operating
conditions, resulting in gradual degradation from near
beginning-of-life to end-of-life. Data from RW9, RW10, and RW11 are used for training and hyperparameter tuning,
whereas RW12 is reserved exclusively for testing.

\subsection{SOH Labels}

The ground-truth SOH labels are derived from the reference-discharge
capacity provided in the NASA dataset. The capacity measured during each
reference-discharge event is used as the supervisory target for
learning-based SOH estimation. Since these measurements are
available only at discrete intervals,
the labels are aligned with the corresponding temporal segments used
for training and testing.

\subsection{Feature Vector Configurations}
\label{sec:feature_config}

To examine the contribution of different information sources, four different
feature configurations are constructed from
UKF-derived latent variables and measured signals. 
In the proposed pipeline, the continuous voltage, current, and temperature time series are first processed sequentially by the UKF to generate time-aligned latent trajectories, including estimated capacity $\widehat{Q}_k$ and ohmic
resistance $\widehat{R}_{s,k}$ at each time index $k$. These
quantities are then paired with the measured signals at the same time
index to form the supervised-learning inputs. Throughout the
supervised learning stage, the reference-discharge capacity is used as
the ground-truth SOH label. The evaluated feature sets are defined as:

\begin{enumerate}
    \item \textbf{Estimated health indicators only:}
    $\mathbf{X} = [\widehat{Q}, \widehat{R}_s]$

    \item \textbf{Raw measurements with estimated capacity:}
    $\mathbf{X} = [V, I, T, \widehat{Q}]$

    \item \textbf{Raw measurements with estimated internal resistance:}
    $\mathbf{X} = [V, I, T, \widehat{R}_s]$

    \item \textbf{Raw measurements with both the estimated health indicators:}
    $\mathbf{X} = [V, I, T, \widehat{Q}, \widehat{R}_s]$
\end{enumerate}

These
configurations enable systematic analysis of how UKF-derived capacity
and internal resistance contribute to SOH estimation, both
independently and in combination with raw measurements.


\subsection{Time-Series Formatting and Normalization}

For the downstream learning model, a single time index $k$ provides one aligned feature vector $\mathbf{X}_k$ and one corresponding SOH target. Thus,
the training set is formed by aggregating all time samples
from RW9, RW10, and RW11, while RW12 is used only for testing. Furthermore, all input features are normalized using Min--Max scaling for training \cite{fan_novel_2020,xu_data-driven_2022}. The
same time-series formatting and scaling rule is then applied for validation and testing to avoid data leakage and maintain consistent feature
distributions across all evaluation stages.

\subsection{Machine Learning Models}
\label{sec:ml_models}

Four neural network backbones are evaluated to examine how the architectural design influences SOH prediction under the same feature-construction and preprocessing protocol. These backbones are
selected to represent complementary paradigms commonly used in battery
prognostics and time-series regression, including convolution-based,
recurrent, and hybrid architectures
\cite{fan_novel_2020,xu_data-driven_2022,
xu_improved_2023,zheng_state_2023}. The selection also supports
comparison from the perspective of TinyML-based deployment
\cite{giazitzis_tinyml_2025,giazitzis_tiny_2024,
chaoraingern_embedded_2025, weng_cnn-based_2025}.

The evaluated models are summarized as follows:
\begin{itemize}
    \item \textbf{CNN:} A lightweight convolutional backbone that
    extracts local features from the input vector and maps the learned
    representation directly to SOH.

    \item \textbf{GRU:} A recurrent backbone that models nonlinear
    dependencies through gated hidden-state transitions.

    \item \textbf{CNN--GRU:} A hybrid backbone that combines
    convolutional feature extraction with a GRU layer to provide local
    representation learning along with compact recurrent modeling.

    \item \textbf{CNN--LSTM:} A hybrid backbone that combines
    convolutional feature extraction with an LSTM layer to capture
    local representation structure along with recurrent dynamics.
\end{itemize}

All models are trained as regression networks that output the SOH estimate. GRU and LSTM are both included because they represent common
recurrent designs for time-series data and have different complexity levels. To ensure fair architectural comparison, all backbones are evaluated under matched optimization settings and identical training, validation, and test partitions.

\subsection{Evaluation Metrics}

Model performance is evaluated on the held-out test cell using three
standard regression metrics: root mean square error (RMSE), mean
absolute error (MAE), and the coefficient of determination ($R^2$).
Let $y_i$ denote the ground-truth SOH at time index $i$,
$\hat{y}_i$ be the predicted SOH, and $N$ be the total number of samples.
The RMSE is defined as
\begin{equation}
\mathrm{RMSE} =
\sqrt{\frac{1}{N} \sum_{i=1}^{N} (y_i - \hat{y}_i)^2 },
\end{equation}
the MAE is defined as
\begin{equation}
\mathrm{MAE} =
\frac{1}{N} \sum_{i=1}^{N} \left| y_i - \hat{y}_i \right|,
\end{equation}
and the coefficient of determination is defined as
\begin{equation}
R^2 =
1 - \frac{\sum_{i=1}^{N} (y_i - \hat{y}_i)^2}
{\sum_{i=1}^{N} (y_i - \bar{y})^2},
\end{equation}
where $\bar{y}$ is the mean of the ground-truth SOH values. RMSE is
a commonly used error estimate, MAE measures the average
absolute deviation, and $R^2$ indicates how well the predicted SOH explains the overall variance of the ground-truth SOH.

\section{Results and Discussion}

\subsection{UKF Estimation Validation}

Before evaluating the learning-based SOH prediction stage, the
performance of the UKF-based joint state and parameter estimation on the RW12 unseen battery dataset is validated.

Fig.~\ref{fig:ukf_voltage}(a) shows the terminal-voltage tracking
performance over the full operating duration, including a zoomed
representative segment. The UKF achieves a voltage RMSE of
0.0021~V with $R^2 > 0.999$, indicating accurate tracking under the
adopted estimation setting.

Fig.~\ref{fig:ukf_voltage}(b) presents the estimated ohmic resistance
$\widehat{R}_s$ over the same degradation period. Although the NASA
dataset does not provide ground-truth resistance measurements for
direct quantitative comparison, the estimated trajectory exhibits a
gradual increase that is qualitatively consistent with the expected
growth of internal resistance during battery aging
\cite{barre_review_2013,vetter_ageing_2005,birkl_degradation_2017,
timilsina_battery_2023}. This supports the use of $\widehat{R}_s$ as
a complementary physics-informed feature for the downstream learning model.

\begin{center}
    \centering
    \includegraphics[width=\linewidth]{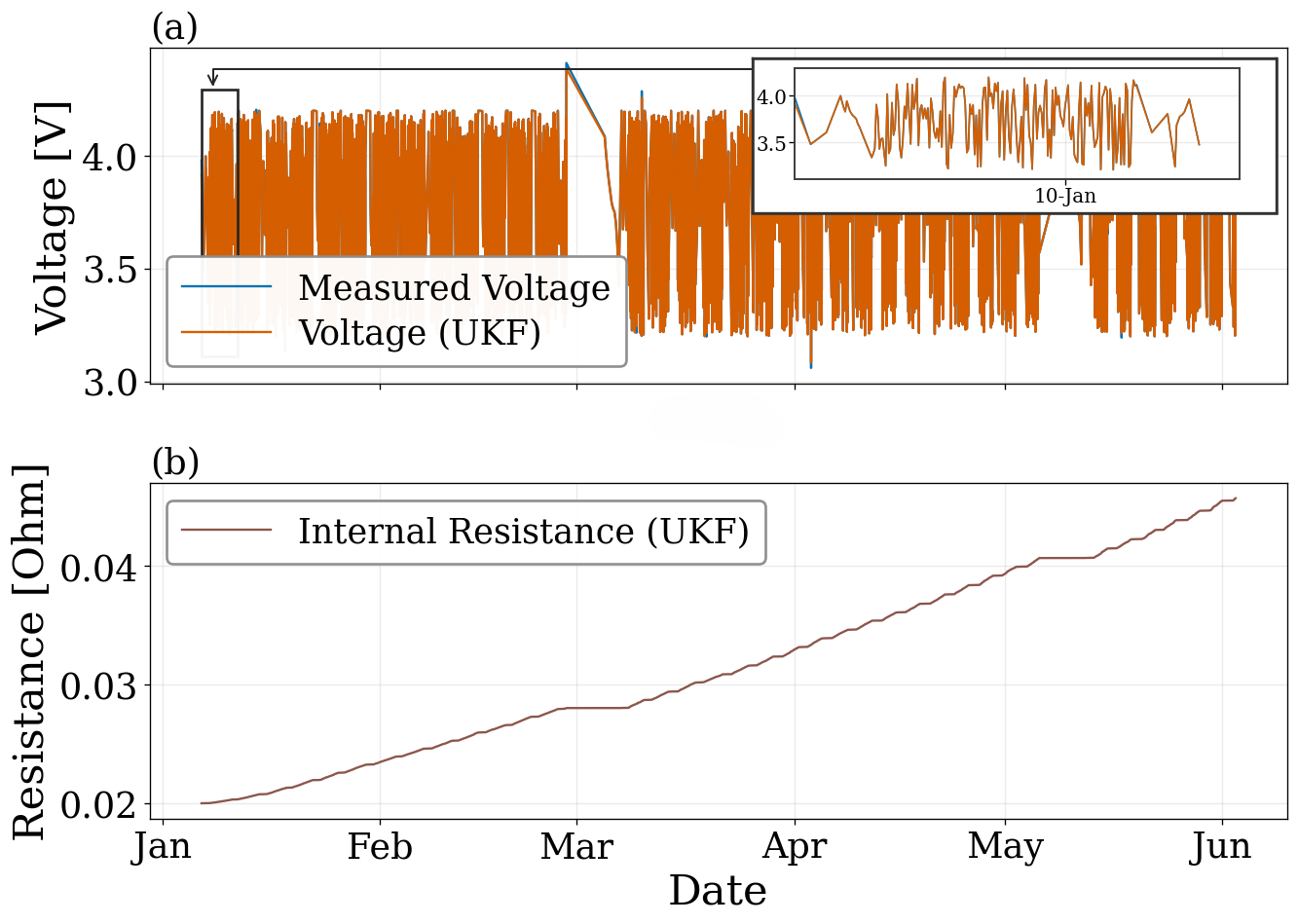}
    \captionof{figure}{UKF estimation results: (a) Measured and UKF-predicted terminal voltage over the complete duration (b) UKF-predicted internal resistance trajectory over the
    same period.}
    \label{fig:ukf_voltage}
\end{center}

Fig.~\ref{fig:ukf_capacity} compares the UKF-estimated capacity
$\widehat{Q}$ with the reference-discharge capacity over the full
degradation trajectory. The estimation achieves an RMSE of
4.5\%, MAE of 4.3\% and $R^2 = 0.89$.

\begin{center}
    \centering
    \includegraphics[width=\linewidth]{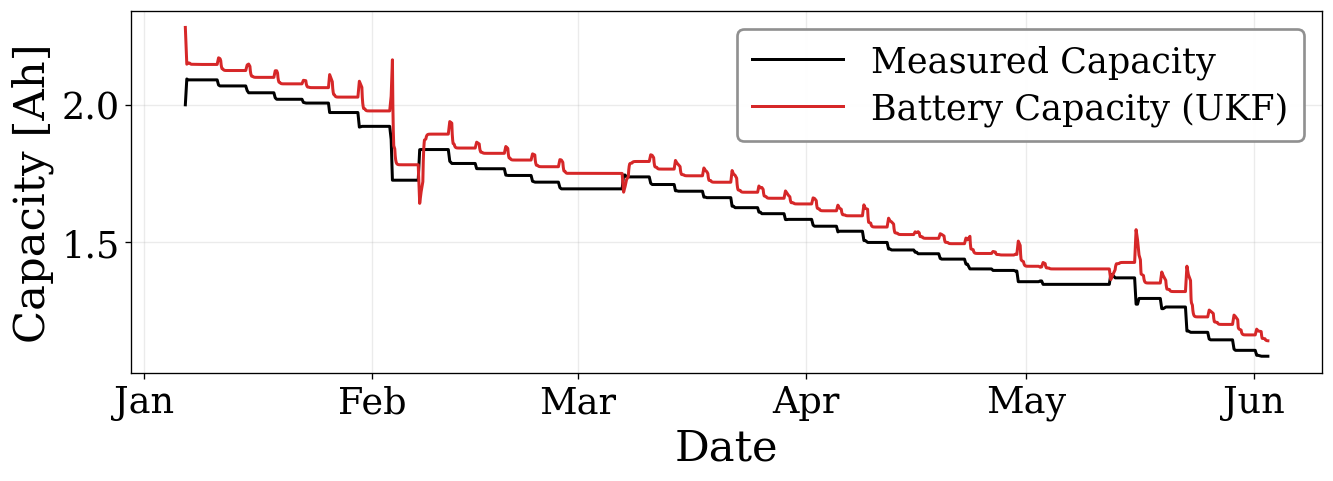}
    \captionof{figure}{UKF-estimated capacity vs
    reference-discharge capacity}
    \label{fig:ukf_capacity}
\end{center}

Although the UKF-estimated capacity captures the overall degradation
trend well,
visible deviation and residual bias remain throughout the battery
lifetime ($RMSE = 4.5\%$). Recent SOH studies emphasize the need for lower error levels since they improve the reliability of SOH-based interpretation and decision-making
\cite{zhang_state--health_2025,wang_physics-informed_2024,giazitzis_tinyml_2025}. Furthermore, the UKF-estimated capacity trajectory remains
dependent on the adopted ECM structure, OCV--SOC parameterization,
and noise covariance setting. This indicates that $\widehat{Q}$ should be
interpreted as an informative but model-dependent intermediate health
indicator rather than the final SOH estimate.

\FloatBarrier

\subsection{Stage I: Architecture Comparison}

\begin{figure}[htbp]
    \centering
    \includegraphics[width=\linewidth]{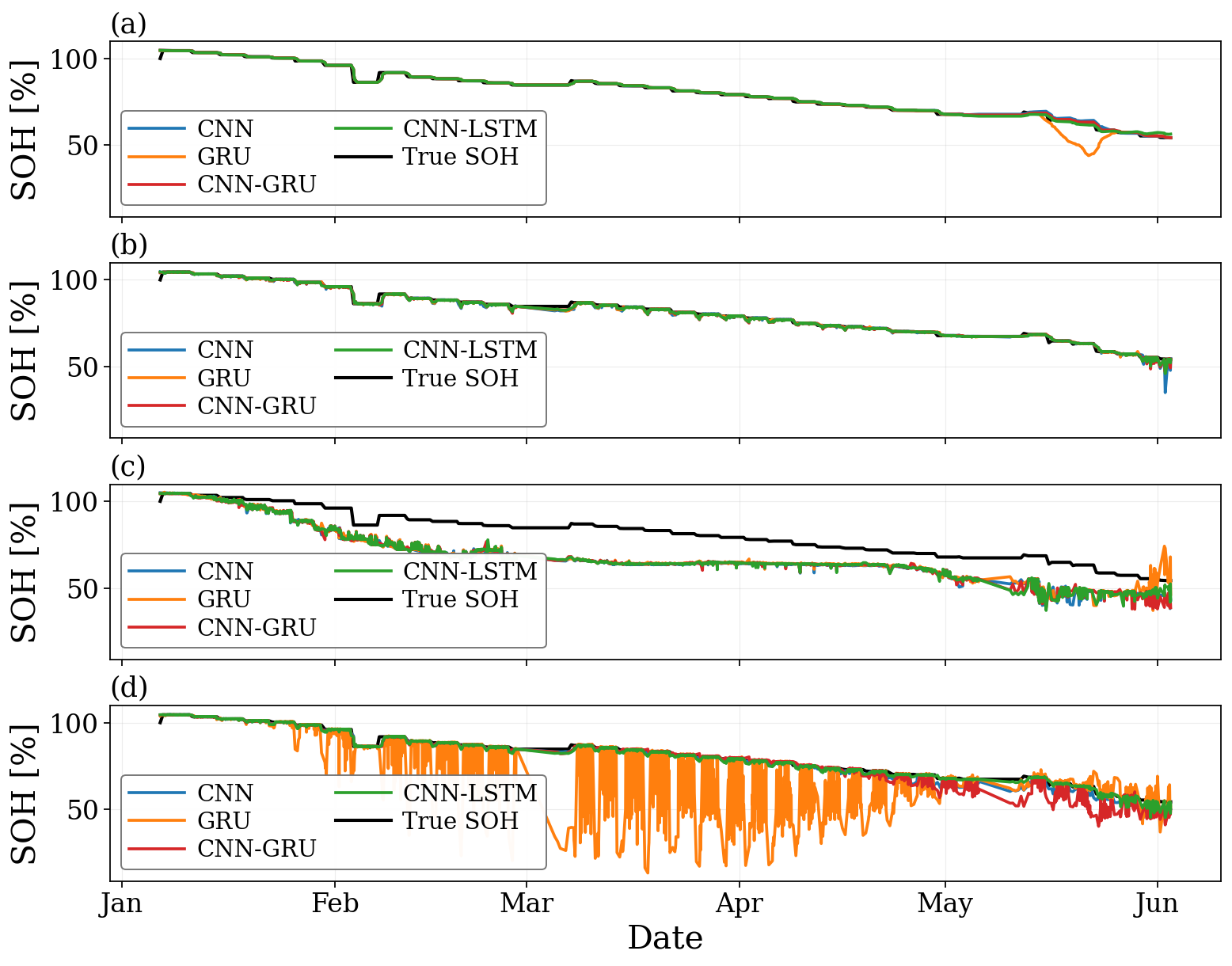}
    \caption{Stage I architecture comparison results using feature configurations: (a) cap\_rs, (b) vit\_cap, (c) vit\_rs, and
(d) vit\_cap\_rs.}
    \label{fig:stage1_result}
\end{figure}

Using the feature configurations defined in
Section~\ref{sec:feature_config} and the neural backbones introduced
in Section~\ref{sec:ml_models}, Stage I performs the initial feature
screening on the unseen battery dataset RW12. Fig.~\ref{fig:stage1_result} shows the predicted and true SOH
trajectories for the evaluated combinations, and the corresponding
quantitative results are summarized in
Table~\ref{tab:stage1_results}.

\begin{table}[!htbp]
\centering
\caption{Stage I Quantitative Performance Comparison (\%)}
\label{tab:stage1_results}
\resizebox{\linewidth}{!}{
\begin{tabular}{c c c c c}
\hline
Feature & Model & RMSE & MAE & $R^2$ \\
\hline
cap\_rs & CNN      & 0.47 & 0.21 & 0.999 \\
        & GRU      & 2.92 & 0.78 & 0.953 \\
        & CNN--GRU & \textbf{0.35} & \textbf{0.10} & \textbf{0.999} \\
        & CNN--LSTM & 0.54 & 0.24 & 0.999 \\
\hline
vit\_cap & CNN      & 0.66 & 0.21 & 0.998 \\
         & GRU      & 0.55 & 0.19 & 0.998 \\
         & CNN--GRU & \textbf{0.52} & 0.20 & \textbf{0.999} \\
         & CNN--LSTM & 0.57 & 0.20 & 0.998 \\
\hline
vit\_rs & CNN      & 14.09 & 12.75 & 0.103 \\
        & GRU      & \textbf{13.70} & \textbf{12.37} & \textbf{0.043} \\
        & CNN--GRU & 13.91 & 12.59 & 0.075 \\
        & CNN--LSTM & 13.86 & 12.48 & 0.066 \\
\hline
vit\_cap\_rs & CNN      & 1.31 & 0.62 & 0.990 \\
             & GRU      & 16.90 & 9.26 & 0.587 \\
             & CNN--GRU & \textbf{0.93} & \textbf{0.41} & \textbf{0.995} \\
             & CNN--LSTM & 3.20 & 1.39 & 0.943 \\
\hline
\end{tabular}
}
\end{table}

Stage I results indicate that feature sets
containing UKF-derived capacity information are substantially more
effective than those excluding it. The cap\_rs configuration yields
the best overall performance, with CNN--GRU achieving an RMSE of
0.35\%, an MAE of 0.10\%, and an
$R^2$ of 0.999. In contrast, the vit\_rs configuration
remains poor across all architectures, indicating that
resistance-related information alone is insufficient for reliable
cross-battery SOH prediction.

Furthermore, backbone selection affects how effectively each feature set is
used. CNN--GRU clearly outperforms the standalone models across all feature configurations except vit\_rs, which motivated evaluating CNN-LSTM as an alternative hybrid architecture. Since LSTM offers a more expressive memory mechanism, it was examined to determine whether the added recurrent complexity could provide a measurable advantage after convolutional feature extraction. However, CNN-GRU performs better than CNN-LSTM across all feature configurations except vit\_rs, where their performance is comparable. This indicates that the additional complexity of LSTM does not yield a meaningful benefit. Accordingly, CNN--GRU is selected as the primary candidate for the later-stage analysis with the cap\_rs feature configuration, and the subsequent sections focus exclusively on this pipeline for hyperparameter tuning and quantization.

\subsection{Stage II: Hyperparameter Tuning (FP32 Models)}

\begin{figure}[htbp]
\centering
\includegraphics[width=\linewidth]{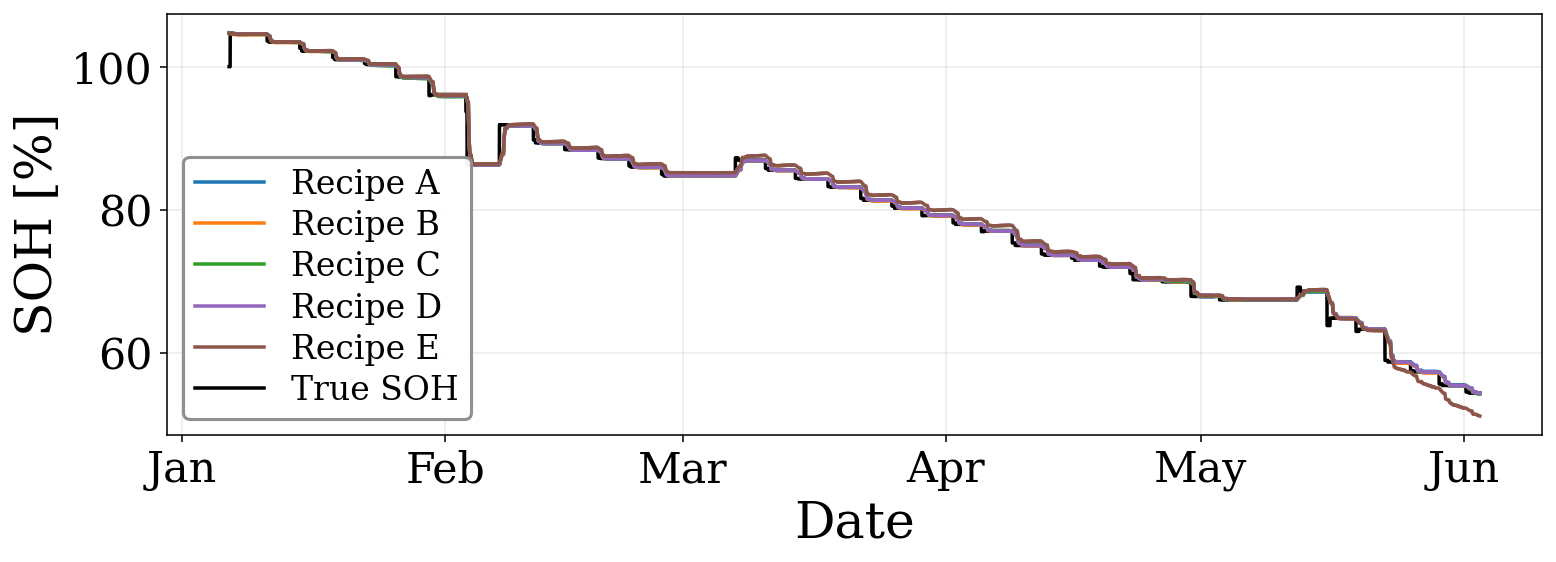}
\caption{Stage II results for the
selected CNN--GRU + cap\_rs pipeline.}

\label{fig:stage2_result}
\end{figure}

Stage II examines how the selected CNN--GRU + cap\_rs pipeline behaves under multiple
full-precision training variants before quantization. Here, FP32
denotes standard single-precision floating-point training and
inference. Recipe A uses the baseline training setting. Recipe B uses
a smaller learning rate than the baseline to encourage smoother
convergence, whereas Recipe C uses a larger learning rate to test
faster but potentially less stable optimization. Recipe D increases
the capacity of the recurrent part of CNN--GRU, i.e., the number of
recurrent hidden units, and Recipe E increases the capacity of the
convolutional block, i.e., the number of convolutional filters.
Fig.~\ref{fig:stage2_result} shows the predicted SOH trajectories on the unseen battery dataset RW12 across Recipes A--E, and
Table~\ref{tab:stage2_fp32_results} summarizes the corresponding
quantitative results.

\begin{table}[!htbp]
\centering
\caption{Stage II Quantitative Performance Comparison (\%)}
\label{tab:stage2_fp32_results}
\normalsize
\begin{tabular}{c c c c}
\hline
Recipe & RMSE & MAE & $R^2$ \\
\hline
A & 0.3498 & 0.1035 & 0.999320 \\
B & \textbf{0.3484} & 0.1092 & \textbf{0.999326} \\
C & 0.3554 & 0.1242 & 0.999298 \\
D & 0.3544 & 0.1110 & 0.999302 \\
E & 0.7699 & 0.4871 & 0.996707 \\
\hline
\end{tabular}
\end{table}

The FP32 results show that the selected CNN--GRU + cap\_rs pipeline is
highly stable across Recipes A--D, with the RMSE values tightly grouped
around 0.35--0.36\%. The best-performing configuration is Recipe B,
which achieves the lowest RMSE (0.3484\%) and the highest
$R^2$ (0.999326), whereas Recipe A gives the lowest MAE (0.1035\%).
These results indicate robustness to hyperparameters, that is, moderate variations in the learning rate
choice and recurrent-block scaling do not disturb the
selected pipeline.

In contrast, Recipe E shows a noticeably larger RMSE (0.7699\%), suggesting that increasing the convolutional block
capacity has an inverse effect on SOH estimation.

\subsection{Stage III: Post-Quantization Evaluation}

\begin{figure}[htbp]
\centering
\includegraphics[width=\linewidth]{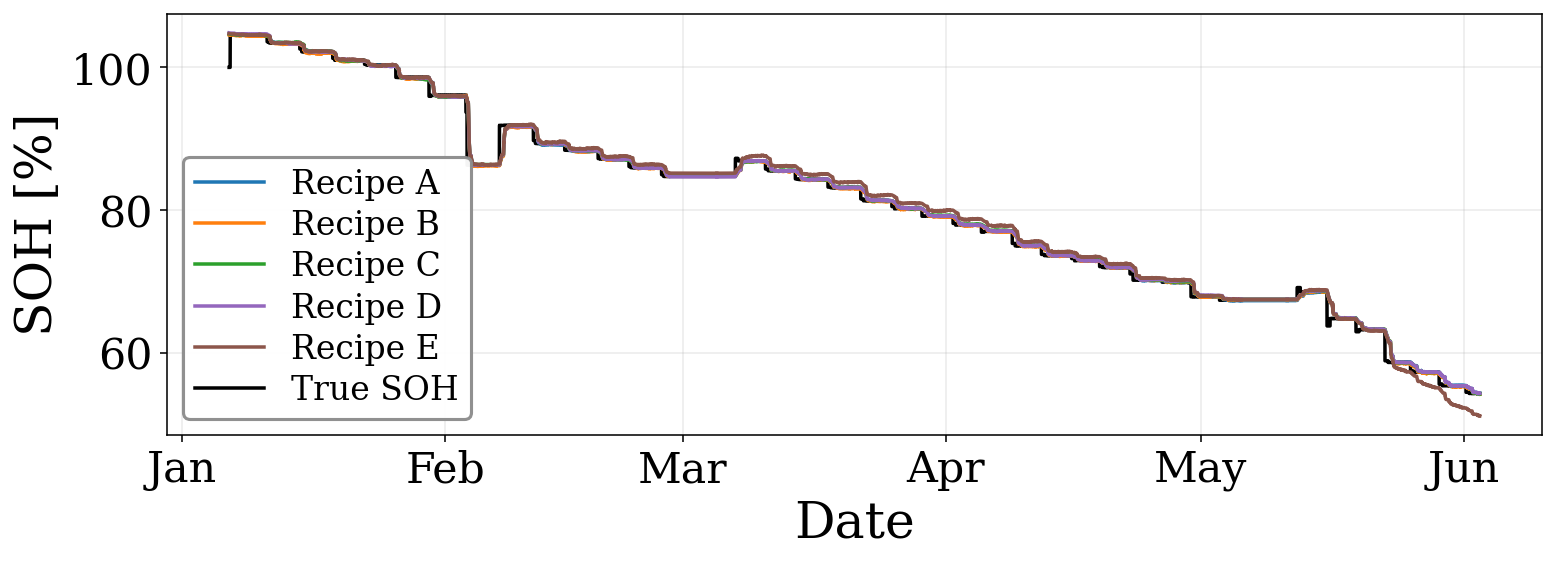}
\caption{Stage III results based on dynamic-range TFLite quantization.}
\label{fig:stage3_result}
\end{figure}

Stage III converts the Stage II CNN--GRU + cap\_rs recipes into
dynamic-range TFLite versions and reevaluates them after
quantization \cite{jacob_quantization_2018,giazitzis_tiny_2024}. In this sense, Stage II serves as the full-precision
reference, whereas Stage III represents the low-precision,
deployment-oriented setting. The same recipe labels are retained
so that each quantized result can be interpreted directly relative to
its FP32 counterpart. Fig.~\ref{fig:stage3_result} shows the
quantized SOH trajectories, and Table~\ref{tab:stage3_quant_results}
summarizes the corresponding quantitative results.

\begin{table}[!htbp]
\centering
\caption{Stage III Quantitative Performance Comparison (\%) for the Quantized CNN--GRU model}
\label{tab:stage3_quant_results}
\normalsize
\begin{tabular}{c c c c}
\hline
Recipe & RMSE & MAE & $R^2$ \\
\hline
A & \textbf{0.3540} & \textbf{0.1197} & \textbf{0.999304} \\
B & 0.3546 & 0.1435 & 0.999302 \\
C & 0.3605 & 0.1350 & 0.999278 \\
D & 0.3614 & 0.1309 & 0.999275 \\
E & 0.7728 & 0.4983 & 0.996682 \\
\hline
\end{tabular}
\end{table}

The quantized results remain highly consistent with the FP32
observations. For the selected CNN--GRU + cap\_rs pipeline, Recipes
A--D remain tightly grouped around 0.35--0.36\% RMSE. The best quantized configuration is Recipe A,
which achieves an RMSE of 0.3540\%, an MAE of 0.1197, and an
$R^2$ of 0.999304.

Recipe E again exhibits substantially larger RMSE (0.7728\%) than the rest, which is consistent with the weaker FP32 behavior
already observed in Stage II. Therefore, quantization introduces negligible degradation for
the recipe sets, confirming that the selected CNN--GRU +
cap\_rs pipeline is well-conditioned for low-precision embedded
inference.

\subsection{Model Compression and Embedded Deployment}
Battery estimation and prognostics on microcontrollers have
been actively studied in recent literature on TinyML
\cite{crocioni_li-ion_2020,mazzi_state_2022,
chaoraingern_embedded_2025,giazitzis_tiny_2024}. Based on the Stage III results, the quantized CNN--GRU + cap\_rs
pipeline with Recipe A is retained as the final candidate for embedded deployment. The reason behind this selection is its highest post-quantization accuracy.

As summarized in Table~\ref{tab:deployment_compression}, dynamic-range quantization reduces the
model size from 310.45~KB to 38.55~KB, corresponding to an 87.58\%
reduction. Furthermore, on
the STM32G474RE microcontroller, the deployed model requires
2.25~KiB RAM and achieves an inference latency of 1.883~ms. These
results show that the selected CNN--GRU + cap\_rs pipeline not only
preserves strong accuracy after quantization but also satisfies the
compact memory and latency requirements expected in practical
battery management systems.

\begin{table}[htpb]
\centering
\caption{Compression and deployment results for the selected CNN--GRU + cap\_rs
pipeline (Recipe A).}
\label{tab:deployment_compression}
\small
\setlength{\tabcolsep}{6pt}
\begin{tabular}{l c}
\hline
Metric & Value \\
\hline
FP32 size (KB) & 310.45 \\
TFLite size (KB) & 38.55 \\
Reduction (\%) & 87.58 \\
RAM (KiB) & 2.25 \\
Latency (ms) & 1.883 \\
\hline
\end{tabular}
\end{table}

\subsection{Comparison with Representative Prior Work}

Direct head-to-head benchmarking across prior SOH studies remains
difficult because datasets, sensing assumptions, target definitions,
and evaluation protocols differ substantially. Nevertheless, several
representative studies help position the proposed framework in a
practical context. Giazitzis \textit{et al.} demonstrated that
TinyML-oriented SOH estimation can achieve strong accuracy with
compact CNN--GRU models, but their approach still relies on raw EIS
features \cite{giazitzis_tinyml_2025}. Similarly, Zhang \textit{et al.}
reported robust hybrid SOH estimation using an EIS-derived health
indicator together with UKF, but impedance measurement remains part of
the sensing pipeline \cite{zhang_state--health_2025}. Wang
\textit{et al.} showed that physics-informed learning can reduce SOH
error using short charging-segment statistical features, although this
design still depends on charge-segment observation and therefore does
not provide truly instantaneous inference \cite{wang_physics-informed_2024}.

These comparisons highlight two practical limitations that remain
common in prior work. Firstly, EIS-based strategies require impedance
measurement, which generally introduces additional sensing hardware,
excitation, or preprocessing requirements beyond the standard signals
already available in battery management systems
\cite{zhang_state--health_2025,santoni_guide_2024,
lazanas_electrochemical_2023,hallemans_operando_2022}. Furthermore,
window- or segment-based approaches introduce intrinsic latency
because the relevant temporal segment must be observed before SOH can
be inferred \cite{wang_state_2019,kohtz_physics-informed_2022}. In contrast, the proposed framework operates directly on signals measured by the BMS $(V, I, T)$, without requiring additional sensing
hardware or explicit temporal aggregation. This makes the framework
more compatible with online, minimum-latency, edge-oriented battery
management applications.

Accordingly, this work contributes a highly accurate SOH estimation framework that integrates EIS-free sensing, window-free
inference, and explicit microcontroller deployment. An additional practical point is that the selected
CNN--GRU + cap\_rs pipeline substantially improves upon the standalone
UKF-based capacity estimate. This indicates that the learning stage is not
merely reproducing the filter output but effectively refining
model-dependent intermediate health indicators into an
accurate SOH estimate.

\section{Conclusion}

This paper presents a physics-informed framework for online
Li-ion battery SOH estimation that combines UKF-based joint
state and parameter estimation with lightweight neural networks.
Rather than using UKF as the final SOH estimator, the proposed method
uses it as an intermediate physical layer that extracts
degradation-related latent variables from online voltage, current,
and temperature signals. The results show that this design enables
effective cross-battery SOH prediction while avoiding direct
dependence on impedance spectroscopy or window-based temporal
aggregation. In particular, the study supports the use of
UKF-derived capacity and resistance estimates as informative
intermediate health indicators, and shows that the compact hybrid
neural network backbone CNN--GRU is well-suited for exploiting these physics-informed inputs.

The later-stage analyses further show that the selected pipeline
remains stable under additional tuning and low-precision evaluation,
supporting its suitability for edge-oriented battery management
applications. Furthermore, this study opens avenues for extending the proposed framework to a wider range of battery chemistries for practical applications.

\appendix

%

\section*{Acknowledgment}
The Industrial Technology Innovation Program (No. P246800277) of the Ministry of Industry, Trade and Energy of korea.

\ifCLASSOPTIONcaptionsoff
  \newpage
\fi

\bibliographystyle{IEEEtran}
\bibliography{references}

\end{document}